\documentclass[%
 reprint,
 superscriptaddress,
 amsmath,amssymb,
 aps,
 prl,
]{revtex4-2}

\usepackage{graphicx}
\usepackage{dcolumn}
\usepackage{bm}
\usepackage{mathtools}
\usepackage{float}
\usepackage[usenames,dvipsnames]{color}
\usepackage[colorlinks=true, citecolor=blue, linkcolor=blue, urlcolor=blue]{hyperref}
\usepackage{cleveref}
\usepackage[nolist]{acronym}
\usepackage{physics}
\usepackage[table]{xcolor}
\usepackage{booktabs}
\usepackage{multirow}
\usepackage{array}
\usepackage{tabularray}
\usepackage{nicematrix}
\usepackage{bbold}
\newcommand{\affiliationBremen}{
Institute for Theoretical Physics and Bremen Center for Computational Materials Science,
University of Bremen, 28359 Bremen, Germany%
}

\newcommand{\affiliationMPSD}{
Max Planck Institute for the Structure and Dynamics of Matter,
Center for Free-Electron Laser Science (CFEL),
Luruper Chaussee 149, 22761 Hamburg, Germany%
}

\newcommand{\affiliationVanderbiltPhysics}{
Department of Physics and Astronomy,
Vanderbilt University,
Nashville, Tennessee 37235, USA%
}

\newcommand{\affiliationVanderbiltECE}{
Department of Electrical and Computer Engineering,
Vanderbilt University,
Nashville, Tennessee 37235, USA%
}

\newcommand{\affiliationRWTHKennes}{
Lehrstuhl f\"ur Theoretische Physik der kondensierten Materie,
RWTH Aachen University,
52074 Aachen, Germany%
}
\begin{document}
\raggedbottom
\title{Fluence-Controlled Reversal of Coherent Interlayer Sliding in a Polar Weyl Semimetal}

\author{Huimin Wang}
\email{huimin@uni-bremen.de}
\affiliation{\affiliationBremen}

\author{Matthew W. Day}
\affiliation{\affiliationVanderbiltPhysics}
\affiliation{\affiliationVanderbiltECE}

\author{Dante M. Kennes}
\affiliation{\affiliationRWTHKennes}
\affiliation{\affiliationMPSD}

\author{Michael~A. Sentef}
\email{sentef@uni-bremen.de}
\affiliation{\affiliationBremen}
\affiliation{\affiliationMPSD}

\date{\today}

\begin{abstract}
In the conventional weak-excitation regime, increasing the strength of optical excitation enhances the amplitude of displacively excited coherent phonons without changing their direction of motion. Here, using real-time time-dependent density-functional theory combined with molecular dynamics, we show that pump fluence alone can reverse coherent interlayer sliding in the polar Weyl semimetal T$_d$-MoTe$_2$. Remarkably, the electronic driving force reverses even though the absorbed energy scales nearly linearly with fluence. This behavior originates from nonlinear photocarrier redistribution among electronic states with oppositely signed electron–phonon couplings and persists for thermalized electronic distributions. Higher-order electron–phonon coupling additionally reshapes the photoexcited potential-energy landscape, enabling one to explore distinct structural pathways toward polarity suppression, reversal, or enhancement, accompanied by Weyl-node evolution using femtosecond laser excitation. Our results provide a microscopic explanation for the anomalous fluence-dependent suppression of coherent sliding observed experimentally and predict its reversal at higher fluences. We posit that analogous force reversals may be present in other material systems, revealing a more general mechanism for directional control of coherent lattice motion with light.
\end{abstract}

\maketitle
\section{Introduction}
Optically driven coherent phonons provide a means of manipulating lattice structures and collective orders on ultrafast timescales
through phase-coherent atomic motion~\cite{Rini2007,Forst2011,Subedi2014,Mankowsky2014,Disa2021}. Beyond mode selectivity, controlling the direction of lattice displacements is crucial for steering structural transitions toward distinct pathways and functional states~\cite{
Juraschek2017,Nova2019,Mankowsky2017}, including opposite chiralities~\cite{Zeng2025Chirality}, ferroaxial helicities~\cite{Zeng2025Ferroaxial}, magnetization reversal~\cite{Basini2024,Davies2024}, and band-gap modulation~\cite{Wang2025a}. Achieving such directional control without altering the excitation of specific modes, electronic momenta, or valleys, however, remains an outstanding challenge.

In van der Waals materials, ultralow-frequency interlayer modes govern the stacking- and twist-dependent quantum properties \cite{Liu2019vdW,Stern2021SlidingFE,Chen2019StackingMagnetism,Duncan2025PhotoinducedTwist}.
Bulk \(T_d\)-MoTe$_2$ offers a compelling platform, where the interlayer sliding mode couples the crystal symmetry, out-of-plane ferroelectric polarization (FP) ~\cite{Sharma2019,Bai2025}, and Weyl semimetallicity below 260 K ~\cite{Sun2015,Jiang2017,Singh2020}. 
The sliding direction sets the evolution pathway, while its amplitude determines the collective states accessed along that pathway. 
Positive sliding suppresses and eventually reverses FP while reducing the separation of oppositely chiral Weyl points (WPs), whereas negative sliding enhances FP and increases the WP separation (Fig.~1) ~\cite{Sie2019}.

\begin{figure*}[t]
    \centering
    \includegraphics[width=0.98\textwidth]{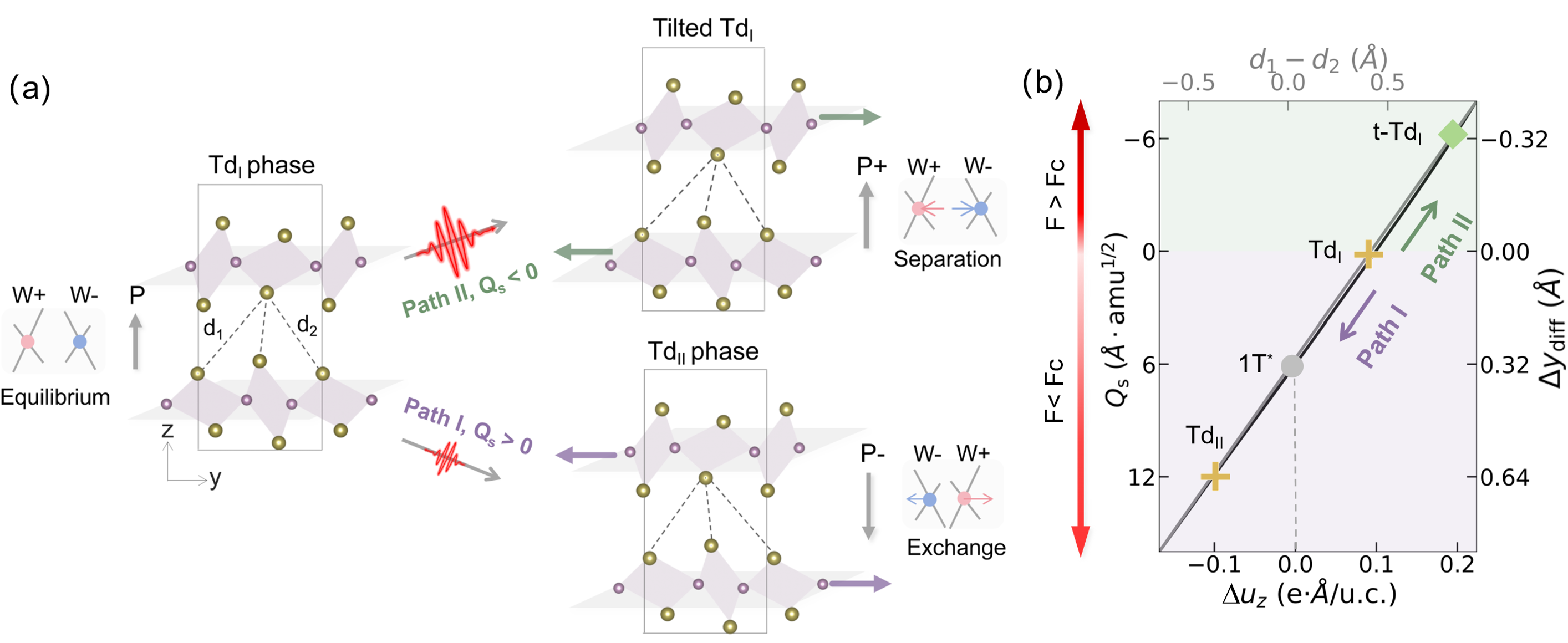}

\caption{\textbf{Fluence-selected transition pathways via directional interlayer sliding in $T_d$-MoTe$_2$.}
(a) Schematic of two evolution pathways below and above the critical pump fluence $F_c$. The equilibrium $T_{d\mathrm{I}}$ phase exhibits an out-of-plane ferroelectric polarization (FP, gray vertical arrows) and four pairs of Weyl points (WPs) of opposite chirality (red and blue crossing points). 
For $F<F_c$ ($F>F_c$), positive (negative) sliding with $Q_s>0$ ($Q_s<0$) is launched, selecting Path I (II). The sliding amplitude determines the accessible states
along each pathway, including whether the barrier toward
$T_{d\mathrm{II}}$ can be crossed (see Fig.~3).
Gray dashed lines mark the interlayer Te--Te distances $d_1$ and $d_2$, whose difference measures the layer stacking mismatch. Purple and green spheres represent
Mo and Te atoms, respectively.
(b) Dependence of $\Delta d=d_1-d_2$ and the relative out-of-plane
dipole moment $\Delta u_z=u_z(Q_s)-u_z(Q_c)$ 
on the sliding coordinate $Q_s$. The corresponding relative interlayer displacement along the $y$ direction,
$\Delta y_{\mathrm{diff}}=\Delta y_{\mathrm{lower}}-\Delta y_{\mathrm{upper}}$ is also shown.
Four representative structural configurations are marked along $Q_s$.}
\label{fig1}
\end{figure*}

Notably, the sliding amplitude decreases above a characteristic
fluence, contrary to linear-response
expectations~\cite{Horstmann2026,Zhang2019,Lafayette2026}.
Within the displacive excitation of coherent phonons (DECP)
picture~\cite{Zeiger1992,Kuznetsov1994}, the electronic
driving force is determined by photocarrier occupations
weighted by the mode-resolved electron--phonon coupling
(EPC)~\cite{Emeis2025,Wang2025a}.
Recent work on $T_d$-WTe$_2$ has attributed the suppression
of coherent sliding to competing forces from electronic states
at different energies~\cite{Horstmann2026}, while a
fluence-induced reversal of the shear-mode oscillation phase
has been observed in $T_d$-TaIrTe$_4$~\cite{Lafayette2026}.
A related theoretical proposal for $T_d$-WTe$_2$ invokes
polarization-selective excitation near Weyl
points~\cite{Guan2021}.

These findings raise the question of how nonlinear optical
excitation reverses the electronic driving force and how
this reversal can be exploited to select distinct structural
pathways.

Here, using real-time time-dependent density-functional-theory based  molecular dynamics (rt-TDDFT-MD), we show that tuning pump fluence at fixed 1.55-eV photon energy controls both the direction and displacement magnitude of photoinduced interlayer sliding in $T_d$-MoTe$_2$.
The reversal originates from a fluence-controlled energy redistribution of photocarriers that changes the sign of the net electronic driving force, while nonlinear EPC reshapes the photoexcited potential-energy surface (PES), leading to distinct lattice trajectories and dynamically accessible states beyond the predictions of the conventional DECP picture. Bonding analysis further connects the sliding direction to photoinduced changes in interlayer Te–Te bonding strength. These findings provide a microscopic basis for ultrafast control of coupled ferroelectricity and topology through selective structural pathways.

The 0.36-THz interlayer-sliding mode involves relative displacements of adjacent layers along the $y$ direction, modifying the stacking configuration and associated properties of $T_d$-MoTe$_2$. Fig.~1 illustrates how tuning the pump fluence selects opposite sliding directions, thereby opening distinct evolution routes.
The mode amplitude is described by the normal coordinate \(Q_s\), with \(Q_s=0\) corresponding to the equilibrium \(T_{d\mathrm{I}}\) phase.
Below the critical pump fluence $F_c$, positive sliding (\(Q_s>0\), Path~I) reduces the interlayer distance asymmetry \(\Delta d=d_1-d_2\) and thus suppresses the out-of-plane polarization.
The centrosymmetric \(1T^*\) structure is reached and the polarization vanishes at the critical displacement \(Q_c=6~\mathrm{amu}^{1/2}\,\mathrm{\AA}\), corresponding to a relative interlayer displacement $\Delta y_{\mathrm{diff}} = 0.32~\mathrm{\AA}$.
Further sliding along this path reaches the oppositely polarized \(T_{d\mathrm{II}}\) minimum near \(Q_s=2Q_c\), with the two polar states separated by the \(1T^*\) saddle point. Consequently, the separation of oppositely chiral WPs decreases and then their relative positions are interchanged upon polarization reversal.
Negative sliding (\(Q_s<0\), Path~II) is pumped with amplified  fluence above $F_c$, by contrast, enhancing the polarization and increasing the WP separation toward pairwise annihilation at the Brillouin-zone boundary and a reduction from eight to four WPs when \(Q_s=-6~\mathrm{amu}^{1/2}\,\mathrm{\AA}\).
WP positions calculated for representative frozen lattice structures are shown schematically in Fig.~1 and quantified in Fig.~S1.
Since bulk Berry-phase polarization is not generally
well defined in semimetals, we characterize the polarity
using the relative unit-cell dipole moment $\Delta u_z$ (see Note~S4 of the Supplemental Material~\cite{SM} for computational details).
Both \(\Delta d\) and $\Delta u_z$ vary nearly linearly with \(Q_s\), providing a direct mapping between the sliding coordinate, polarity and  topology.

\begin{figure}[t]
\centering
\includegraphics[width=\linewidth]{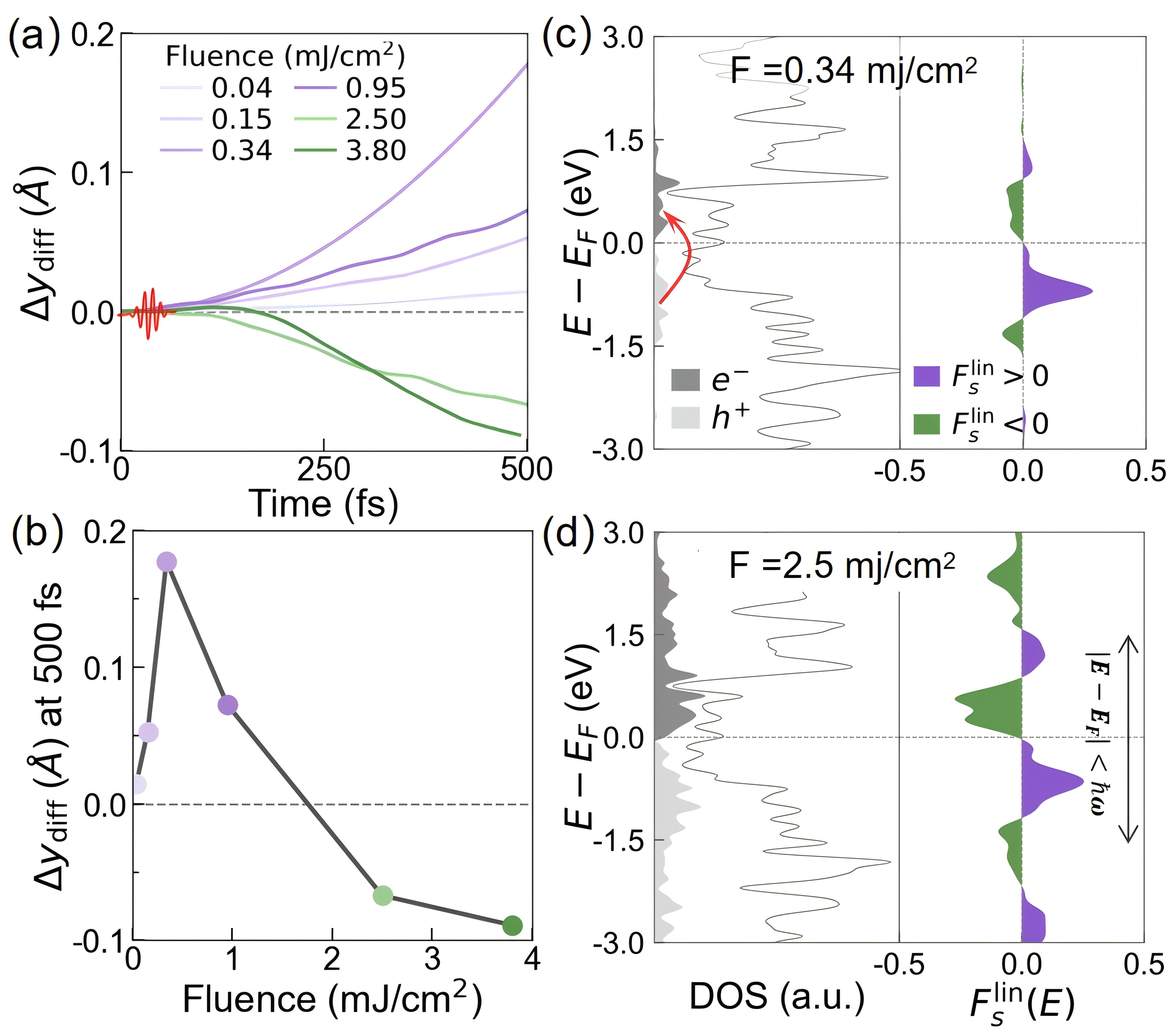}
\caption{\textbf{Fluence-controlled sliding dynamics and the electronic driving force.}
(a) Real-time sliding dynamics quantified by $\Delta y_{\mathrm{diff}}(t)$ under different fluences. Purple and green curves indicate positive and negative sliding, respectively.
(b) Nonmonotonic fluence dependence of the sliding displacement at $t=500$ fs.
(c) Energy-resolved photocarrier distributions at the end of the laser pulse (left) and their contributions to the driving force of the sliding mode $F^{\mathrm{lin}}_s(E)$ (right) at $F=0.34$ mJ/cm$^2$.
The force is estimated using linear EPC matrix elements.
Dark (light) gray filled regions represent photogenerated electrons (holes); purple (green) regions indicate forces triggering positive (negative) sliding. All shaded regions are scaled by a factor of 2 for clarity.
(d) Same as (c), but for $F=2.5$ mJ/cm$^2$. The 1.55-eV linear optical absorption window is indicated.}
\label{fig2}
\end{figure}

To access these quantum phases controllably, we apply $x$-polarized 1.55-eV Gaussian pulses with a pulse duration of 8.3 fs. The fluence is varied from 0.04 to $4~\mathrm{mJ\,cm^{-2}}$ by changing the peak electric-field amplitude, with values comparable to experimentally accessible fluences (see Note~S2).
The coupled electronic and ionic dynamics are simulated using rt-TDDFT-MD (see Note~S1). The lattice response is dominated by antiparallel $y$-displacements of adjacent layers, with the time evolution of relative displacement $\Delta y_{\mathrm{diff}}(t)$ at different fluences shown in Fig.~2(a).
Projection of the atomic displacements onto zone-center phonon eigenvectors identifies the interlayer-sliding mode as the dominant excitation (Fig.~S2).

Directional sliding sets in immediately after photoexcitation. The $\Delta y_{\mathrm{diff}}$ at 0.5 ps summarized in Fig.~2(b), exhibits a pronounced nonmonotonic fluence dependence: it initially increases along the positive sliding, then decreases toward zero at a critical fluence $F_c \approx 1.8~\mathrm{mJ\,cm^{-2}}$, and finally reverses sign at higher fluences.
The accompanying changes in polarization arise predominantly from photoinduced sliding distortion rather than from direct photocarrier excitation (Fig.~S3).

We confirm that photoinduced nonequilibrium carriers launch the sliding mode through electron-phonon interactions, consistent with previous studies~\cite{Emeis2025,Guan2021}, while nonlinear phonon coupling plays only a minor role (Fig.~S4). 
Within the DECP picture,  nonequilibrium electronic states are rapidly established on the timescale of the initial lattice response, triggering coherent atomic displacement toward a quasi-equilibrium geometry by modifying the free-energy landscape\cite{Kuznetsov1994,Zeiger1992,Wang2025a,Emeis2025,Caruso2023}.
Considering the fast electron decoherence ~\cite{Emeis2025,Caruso2023,Wang2025a}, the electronic driving force is mainly determined by 
occupation changes \(\Delta f_{n\mathbf{k}}(t)=f_{n\mathbf{k}}(t)-f_{n\mathbf{k}}(0)\) and can be expressed as \(F_s(t)=-\sum_{n\mathbf{k}}\Delta f_{n\mathbf{k}}(t)g^s_{n\mathbf{k}}\), where \(g^s_{n\mathbf{k}}\) is the EPC matrix element of the sliding mode. Here, we evaluate the occupations at the end of the pulse \(t_0=40~\mathrm{fs}\), when the electronic distribution is established while the lattice has barely moved. Subsequent electronic thermalization preserves the direction of the driving force, as discussed below.
Further, considering the first-order EPC term $g^{s,\mathrm{lin}}_{n\mathbf{k}}=\left.\partial\varepsilon_{n\mathbf{k}}/\partial Q_s\right|_{\mathbf{Q}_0}$, the resulting electronic force $F_s^{\mathrm{lin}}(t_0)=-\sum_{n\mathbf{k}}\Delta f_{n\mathbf{k}}(t_0)g^{s,\mathrm{lin}}_{n\mathbf{k}}$ shifts the local PES minimum away from its initial equilibrium position. The sign of this force determines the direction of the shift and thus the direction of pumped sliding motion.

The fluence-dependent occupation changes $\Delta f_{n\mathbf{k}}(t_0)$
give rise to a nonmonotonic variation of $F_s^{\mathrm{lin}}$, 
with a sign reversal near $F_c$, capturing the overall trend 
of the directional sliding response (Fig.~S5).
To identify the responsible electronic states for force reversal, we analyze the energy-resolved $\Delta f_{n\mathbf{k}}(t_0)$ and the contributed force components by summing over \(n\mathbf{k}\) within intervals $[E,E+dE]$.
As shown in Fig.~2(c), at $F = 0.34~\mathrm{mJ\,cm^{-2}}$, photocarriers predominantly populate states within the single-photon absorption window \(|E-E_F|<1.55\)~eV, yielding a net positive force. With increasing fluence (Fig.~2(d), also see Figs.~S5 and S6), negative-force contributions grow within this window and are further enhanced by higher-energy excitations, together compensating the growing positive response and eventually reversing the driving direction. Meanwhile, the momentum-space distribution of photocarriers retains a similar pattern (Fig.~S7).

\begin{figure}[t]
\centering
\includegraphics[width=\columnwidth]{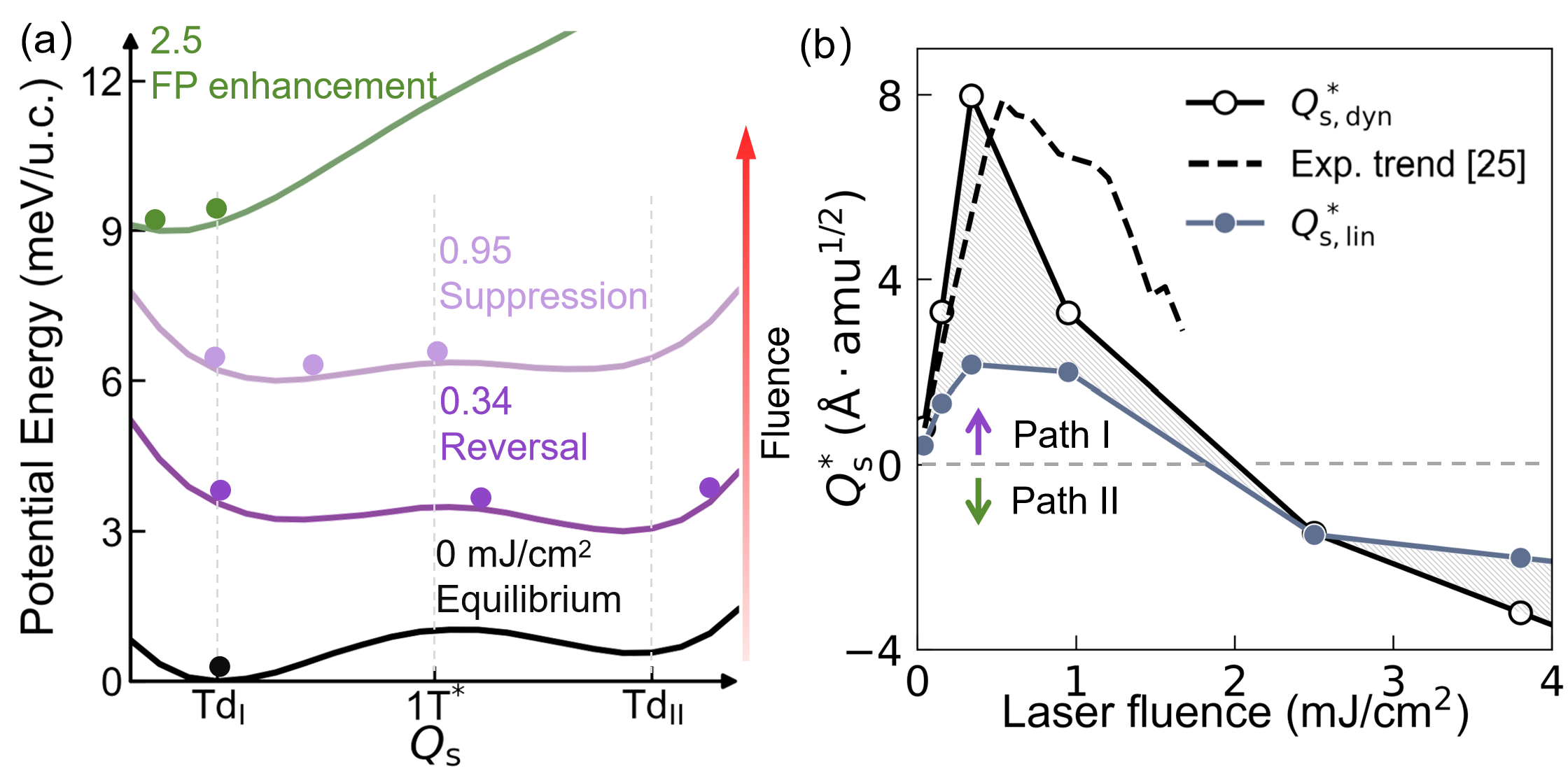}
\caption{\textbf{Nonlinear reshaping of the photoexcited potential-energy surface and fluence-dependent sliding distortion.}
(a) Photoexcited PESs along the sliding coordinate at different fluences. The 
dots mark the initial, time-averaged, and final positions of trajectories propagated on each PES.
(b) Fluence dependence of the time-averaged sliding distortion $Q_s^*$ obtained from PES dynamics (black) and estimated within the linear EPC regime (blue), compared with the experimental trend (dashed). Experimental incident fluence is rescaled as \(F_{\mathrm{eff}}=0.35F_{\mathrm{exp}}\) to account for optical attenuation at 1.55~eV and sample-depth averaging (see Note~S2 for details). The sliding amplitude extracted from transient reflectivity (in arbitrary units)
is scaled by a factor of 4 for qualitative comparison of its fluence dependence.}
\label{fig:fig3}
\end{figure}

The occupation changes extending well beyond the single-photon excitation window, even accounting for the finite spectral bandwidth of the pulse, point to nonlinear photoexcitation.
Remarkably, while the total absorbed energy remains
approximately linear in fluence (Fig.~S8), its microscopic distribution among electronic states changes sufficiently to reverse the electronic driving force. This demonstrates that a
qualitatively nonlinear lattice response can emerge without an appreciable nonlinearity in the total optical energy absorption.
The fluence-dependent redistribution of photocarriers in energy space enables control over both the direction and amplitude of coherent phonons without substantially altering their momentum distribution. The driving force is thus expected to be less sensitive to momentum or valley relaxation.
Fluence therefore serves as a pathway-selection knob, beyond the conventional weak-excitation regime where electronic occupation changes are proportional to fluence, i.e., $\Delta f_{n\mathbf{k}}(F) \approx F a_{n\mathbf{k}}$, with fluence-independent coefficients $a_{n\mathbf{k}}$, and the driving force thereby linearly scales with fluence and cannot change its sign within this regime ~\cite{Kuznetsov1994,Hao2024,Wang2025a}.

Having clarified the microscopic origin of directional sliding,
we next examine how the fluence-dependent sliding amplitude
governs the accessible structural configurations along each
pathway (Fig.~1(b)).
Within the conventional DECP picture based on linear EPC
and the harmonic approximation, the PES minimum shifts by
$Q^*_{s,\mathrm{lin}}=F_s^{\mathrm{lin}}(t_0)/\omega_s^2$
(blue line in Fig.~3(b)), where $\omega_s$ is the equilibrium
phonon frequency.
This displaced minimum defines the time-averaged lattice
distortion, i.e., the center of the cosine-like coherent
oscillations~\cite{Wang2025a,Emeis2025}.
By neglecting subsequent force relaxation,
$|Q^*_{s,\mathrm{lin}}|$ is expected to provide
an upper estimate of the effective distortion.
However, the oscillation centers $Q^*_{s,\mathrm{fit}}$,
extracted from cosine fits to the first 0.5 ps of the
real-time trajectories,
generally exceed $Q^*_{s,\mathrm{lin}}$ in magnitude,
with a pronounced fluence-dependent deviation,
particularly at intermediate fluences
(e.g., $0.34~\mathrm{mJ\,cm^{-2}}$).

To understand this fluence-dependent underestimation, the full \(Q_s\)-dependent PES is constructed using constrained DFT with non-equilibrium electron occupation \(f_{n\mathbf{k}}(t_0)\). The sliding coordinate is then propagated on the quasi-steady PES to obtain the time-averaged displacement \(Q_{s,\mathrm{dyn}}^*\) (black solid line in Fig.~3(b), see Note~S1 for calculation details). As shown in Fig.~3(a), photocarrier excitation not only shifts the PES minimum, but also reshapes its curvature, asymmetry and barrier height through the higher-order EPC terms, \(U_{\mathrm{neq}}(Q)-U_{\mathrm{neq}}(0)
\approx U_{\mathrm{eq}}(Q)-U_{\mathrm{eq}}(0)
+\sum_{n\mathbf{k}}\Delta f_{n\mathbf{k}}
[g_{n\mathbf{k}}^{(1)}Q
+\frac{1}{2}g_{n\mathbf{k}}^{(2)}Q^2+\cdots]\), where \(g_{n\mathbf{k}}^{(m)}=
\left.\partial^m\varepsilon_{n\mathbf{k}}/\partial Q^m
\right|_{Q=0}\)~\cite{Emeis2026}. Therefore, $Q_{s,\mathrm{dyn}}^*$ additionally encodes intrinsic phonon anharmonicity and, more importantly, the effect of non-equilibrium nonlinear EPC, as compared with $Q_{s,\mathrm{lin}}^*$.

With increasing fluence, the photoexcited PES is initially shifted and tilted toward positive \(Q_s\), with reduced barrier height and local curvature. Once the photoinduced energy exceeds the lowered transition barrier, FP flipping between the two polar states becomes accessible at \(F=0.34~\mathrm{mJ\,cm^{-2}}\).
At higher fluence, the weakened driving force restores the PES toward its equilibrium shape and blocks polarity switching again at \(F=0.95~\mathrm{mJ\,cm^{-2}}\). Above the critical fluence, the reversed force shifts the PES toward negative \(Q_s\), opening another dynamical route (see Fig.~S9 for the trajectories propagated on these PESs).
Compared with $Q_{s,\mathrm{lin}}^*$, $Q_{s,\mathrm{dyn}}^*$ captures the particularly enhanced positive sliding near $0.34~\mathrm{mJ\,cm^{-2}}$, a feature also evident in the transient displacement at 0.5 ps obtained from the rt-TDDFT-MD simulations (Fig.~2(b)). 
Beyond the linear-EPC estimate, the full nonequilibrium PES incorporating higher-order EPC contributions reveals distinct lattice trajectories, including barrier crossing. 
Nonlinear photoexcitation thus selects the direction of coherent lattice motion, whereas nonlinear electron–phonon coupling determines the accessible structural configurations along the selected pathway.

Having established the role of the nonthermal occupation in initiating the low-frequency sliding motion, we next examine the effect of electronic thermalization.
To this end, we replace the initial nonthermal occupations with energy-matched Fermi--Dirac distributions characterized by an effective electronic temperature $T_{\mathrm{e}}^{\mathrm{eff}}$ and evaluate the corresponding PESs (see Note~S7 and Fig.~S10). 
The resulting PESs exhibit the similar fluence-dependent
reversal in the direction of the minimum shift and
characteristic changes in shape, yielding similar
fluence-dependent transition regime.
Notably, at $0.34~\mathrm{mJ\,cm^{-2}}$ ($T_{\mathrm{e}}^{\mathrm{eff}}\approx4000~\mathrm{K}$), the strongly reduced barrier favors polarization switching. 
These results suggest that the selective sliding pathways
initiated by nonthermal photocarriers can remain robust
against electronic thermalization. The resulting structural
changes may persist for some time before substantial decay
of the electronic driving force due to photocarrier
recombination on timescales of several to tens of
picoseconds~\cite{Sie2019,Dai2015,Ji2021}, with phonon
damping occurring on longer
timescales~\cite{Sie2019,Zhang2019,Horstmann2026}.

Our calculated \(Q_{s,\mathrm{dyn}}^*\) qualitatively reproduces the experimental trend measured in \(T_d\)-MoTe$_2$ under similar pumping conditions~\cite{Zhang2019} (Fig.~3(b)). 
In addition to the proposed interpretation of inhomogeneous structural symmetry changes, our results reveal an intrinsic microscopic
mechanism for the anomalous shear-mode suppression through nonlinear light-matter interaction. 
Similar fluence-dependent phenomena have been reported in related Weyl semimetals, including amplitude suppression and phonon softening in $T_d$-WTe$_2$~\cite{Horstmann2026}, and sliding-direction reversal with nonmonotonic amplitude dependence in $T_d$-TaIrTe$_4$~\cite{Lafayette2026}.
These independent observations suggest the robustness of fluence-control strategy and its broader applicability across layered polar materials. 
\begin{figure}[t]
\centering
\includegraphics[width=\linewidth]{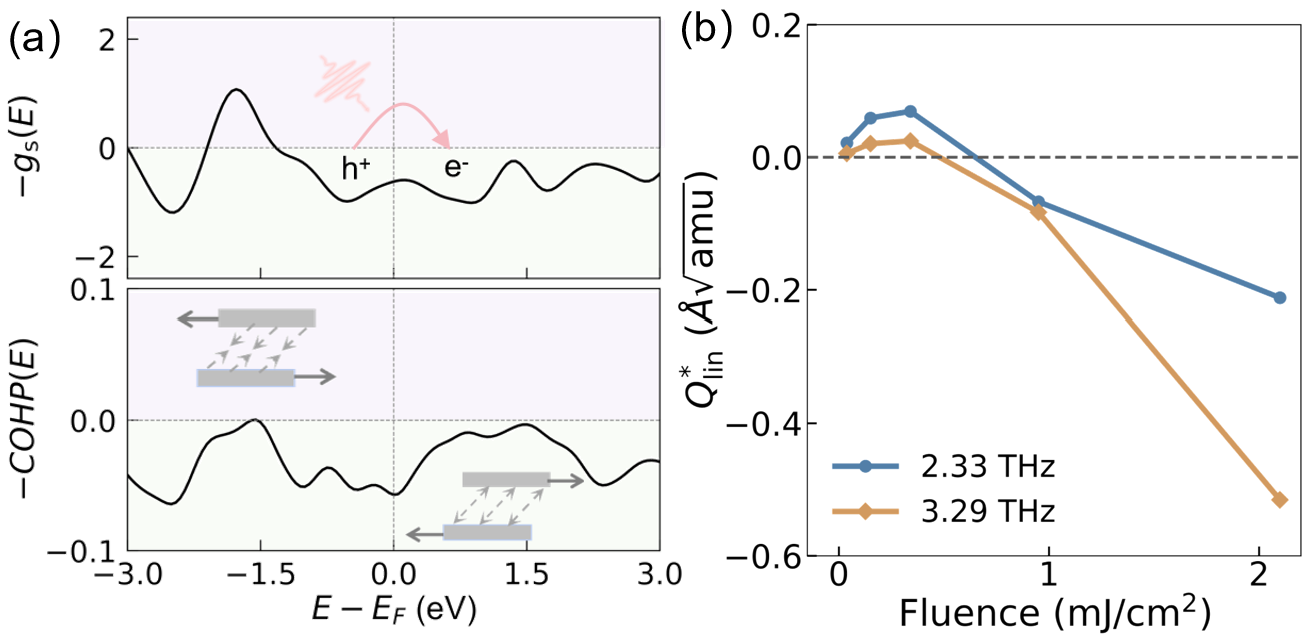}
\caption{\textbf{Microscopic bonding interpretation and generality of the force-reversal mechanism.}
(a) Energy-resolved, sliding-mode EPC \(g_s^{\mathrm{lin}}(E)\) and $-\mathrm{COHP}(E)$ of nearest-neighbor interlayer Te--Te pairs, showing their similar energy dependence. By convention, positive (negative) values of $-\mathrm{COHP}$ represent bonding (antibonding) strength.
(b) Fluence dependence of $Q_{\mathrm{lin}}^*$ estimated for two  intralayer optical modes (see eigenvectors in Fig.~S13).
 }
\label{fig:sliding_schematic}
\end{figure}

To explore the transferability of sliding control, we finally analyze the energy-dependent \(g_s^{\mathrm{lin}}(E)\).
Its profile closely resembles the energy-resolved negative crystal orbital Hamilton population ($-$COHP) of four nearest-neighbor interlayer Te--Te pairs (Fig.~4(a)), which characterizes the bonding and antibonding nature of electronic states~\cite{Dronskowski1993,Wang2025b}. The antibonding force along Te-Te pairs has a dominant $y$ component driving negative sliding ($Q_s < 0$),
while the out-of-plane components largely cancel between sublayers (see inset of Fig.~4(a) and Fig.~S11). Thus, the selective enhancement of interlayer Te–Te bonding (anti-bonding) by laser pumping favors the positive (negative) sliding and may also underlie the contrasting sliding-frequency renormalization, manifested as softening (hardening), respectively.  
For van der Waals materials with analogous stacking sequences, such as $T_d$-WTe$_2$ and $T_d$-TaIrTe$_4$, this picture may provide a similar mechanism for triggering directional sliding.
Sliding reversal also occurs under 1-eV excitation, but from negative to positive sliding with enhanced fluence (Fig.~S12), further supporting an electronic-state-selective mechanism
rather than a generic structural preference at high fluence. 
The force reversal observed for intralayer optical modes highlights the generality of the mechanism (Fig.~4(b)), which requires neither interlayer sliding nor Weyl topology.
The exceptionally soft sliding mode  converts this reversal into a particularly large structural response with significant consequences for polarity and topology.

In summary, our rt-TDDFT-MD simulations establish optical
excitation strength as a parameter for selecting the direction,
rather than merely the amplitude, of coherent lattice motion.
In $T_d$-MoTe$_2$, nonlinear redistribution of photocarriers
among electronic states with oppositely signed EPC reverses
the electronic driving force despite the nearly linear scaling
of absorbed energy with fluence. This mechanism provides a
microscopic explanation for the anomalous suppression of
coherent sliding observed experimentally and predicts
bidirectional sliding at fixed pump frequency and polarization.

Our results reveal two complementary nonlinearities governing
optical lattice control: nonlinear photocarrier redistribution
selects the direction of motion, whereas higher-order EPC
reshapes the photoexcited PES and determines the accessible
structural configurations. In $T_d$-MoTe$_2$, this interplay
opens distinct pathways toward polarity suppression, reversal,
or enhancement, accompanied by Weyl-node evolution and
potentially enabling ultrafast control of Berry-curvature-driven
nonlinear Hall responses~\cite{Sodemann2015,Ma2019,Day2024,
Moldavskaya2026}.

The persistence of force reversal for thermalized electronic
distributions and the analogous force reversals predicted for
intralayer optical modes highlight the generality of the
underlying mechanism. Our findings thus extend the conventional
displacive excitation picture and reveal a broadly applicable
principle for directional control of solids with light.

\section{Data availability}
The data that support the findings of this study
are available from the corresponding author upon
reasonable request.
\section{Acknowledgments}
\begin{acknowledgments}
We thank Sheng Meng, Daqiang Chen, Shengjie Zhang, and Chenyu Wang at the Institute of Physics, Chinese Academy of Sciences,
for technical assistance with the computational software and helpful discussions.
H.W. and M.A.S. were funded by the European Union (ERC, CAVMAT, project no.~101124492). Views and opinions expressed are however those of the author(s) only and do not necessarily reflect those of the European Union or the European Research Council. Neither the European Union nor the European Research Council can be held responsible for them. D.M.K. and M.A.S. acknowledge funding by the Deutsche Forschungsgemeinschaft (DFG, German Research Foundation) through project no.~531215165 (Research Unit OPTIMAL). 
\end{acknowledgments}

\bibliography{references}

\end{document}